\documentclass[conference]{IEEEtran}
\IEEEoverridecommandlockouts
\usepackage{cite}
\usepackage{amsmath,amssymb}
\usepackage{graphicx}
\usepackage{booktabs,array,tabularx}
\usepackage{xcolor}
\usepackage[hidelinks]{hyperref}
\usepackage{url}

\newcommand{\kms}{\,km\,s$^{-1}$}
\newcommand{\KB}{\textbf{KickBench-3D}}
\newcommand{\KBP}{\textbf{KickBench-6D}}

\newcommand{\phys}[1]{\mbox{physics-#1}}

\begin{document}

\title{Validating Autonomous Scientific Modeling:\\
Agent Skills and Black-Hole Recoil Prediction}

\author{%
\IEEEauthorblockN{Tousif Islam\IEEEauthorrefmark{1},
and Digvijay Wadekar\IEEEauthorrefmark{1}}
\IEEEauthorblockA{\IEEEauthorrefmark{1}Center for Gravitational Physics,
University of Texas at Austin, Austin, TX 78712, USA}
\IEEEauthorblockA{\texttt{tousif.islam@austin.utexas.edu}}
}

\maketitle

\begin{abstract}
AI coding agents can build predictive models with little supervision, but low test error alone does not establish that their models respect known physics or that their error estimates are reliable.
We study these questions using black-hole recoil, the kick a remnant receives when gravitational waves carry away momentum during a merger.
We ask agents to predict recoil speeds from simulations of binaries with spins along the orbital axis or tilted away from it.
We use expert-written code to score the submitted models on held-out simulations and check them against known physical constraints.
We assess the agents’ error estimates against the measured test errors.
Across 209 sessions with 15 language models, we compare agents working without skills, with scientific skills that package domain knowledge, code, and instructions, and with skills plus an expert-designed validation loop that checks candidate models before selection.
We find that models with similar test errors can differ substantially in which physical checks they pass.
For binaries with spins along the orbital axis, combining skills with the validation loop reduces typical prediction errors by 57--64\% across the three language models in this comparison, and all nine resulting recoil models pass every physical check.
For binaries with tilted spins, the gains from skills are small compared with the run-to-run variation in the prediction error under the same conditions.
On this task, agents given skills underestimate their errors less often, but the skills also advise them to report slightly higher errors.
Raising the estimates from agents without skills by 10\% produces the same number of underestimates as giving agents the full skills.
Our results show how scientific guidance can improve agent-built models in gravitational-wave astronomy.
\end{abstract}

\section{Introduction}

AI coding agents are beginning to carry out scientific research tasks with little supervision, including fitting predictive models and reporting validation errors~\cite{Lu2024aiscientist,Chen2024scienceagentbench,Majumder2024discoverybench}.
For scientific use, the models they build must also respect known physical constraints, and the errors they report should reflect performance on unseen data.
One way to help agents meet these requirements is to give them scientific skills that package domain knowledge, code, and validation instructions.
Curated skills improve task completion on average in SkillsBench, although their effects vary across tasks~\cite{Li2026skillsbench}.
An executable validation loop can also give agents feedback on candidate models while they are still deciding which one to submit.

\begin{figure}[t]
\centering
\includegraphics{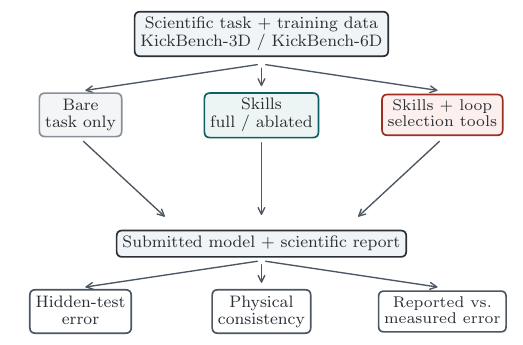}
\caption{Evaluation of agent-built recoil models on \KB{} and \KBP{}.
Within each task, agents receive the same training data and submit a recoil predictor and estimates of its test errors.
We score the predictors on held-out simulations, apply physical checks, and assess the reported errors against those we measure.
More details are in Section~\ref{sec:arms}.}
\label{fig:workflow}
\end{figure}

In gravitational-wave astronomy, gwBenchmarks provides research tasks for coding agents, including black-hole remnant prediction with independent scoring~\cite{Islam2026gwbenchmarks}.
GWAgent uses feedback from comparisons with simulations to construct an analytic waveform surrogate for eccentric binary-black-hole mergers~\cite{Islam2026gwagent}.
Both studies illustrate a common problem in the field: we need fast models fitted to numerical simulations that also behave as expected where simulations are sparse.
This raises two questions for agent-built models.
Do fits with low prediction errors also satisfy known physical constraints?
Can the agents estimate the errors of their own fits before seeing the test data?
We use black-hole recoil to examine these questions and test what changes when agents receive scientific skills and executable validation.

Black-hole recoil is the kick imparted to a merger remnant when gravitational waves carry away linear momentum.
The kick speed depends on the masses and spins of the two black holes and can reach several thousand km\,s$^{-1}$~\cite{Gonzalez2007unequal,Campanelli2007superkick,Lousto2011hangup}.
A kick above the escape speed of a star cluster ejects the remnant and prevents it from taking part in a subsequent merger in that cluster~\cite{Gerosa2017escape}.
Recoil can also displace a supermassive black hole from the center of its host galaxy and change how much gas it accretes~\cite{Blecha2008growth,Blecha2011mergers}.
Numerical relativity (NR) predicts these kicks by solving Einstein's equations through merger, and a single simulation can take weeks or months on a supercomputer~\cite{Blackman2015surrogate}.
Population studies therefore use fast recoil models fitted to existing simulations~\cite{Merritt2004consequences,IslamWadekar2025recoil,IslamWadekarKhanna2026}.
A fit can predict kicks accurately on held-out simulations and still miss the expected decrease in recoil speed when one black hole is much heavier than the other.

We use two benchmark tasks.
In \KB{}, both spins lie along the orbital axis, and the agent predicts the recoil speed from the mass ratio and the two signed spin components along that axis.
In \KBP{}, the spins can tilt away from the orbital axis and change direction as the black holes approach merger.
The six inputs omit the common orientation of the in-plane spins relative to the line joining the black holes.
Changing this orientation can change the recoil speed even when all six supplied inputs stay fixed.

Across 209 sessions with 15 language models, we compare agents working without skills, with skills, and with skills plus an executable validation loop (Fig.~\ref{fig:workflow}).
The loop checks candidate fits and guides the agent's choice of which fit to submit.
We also vary the content of the skills on \KBP{}.
We find that models with similar test errors can differ substantially in which physical checks they pass.
On \KB{}, combining skills with the validation loop reduces the median run score by 57--64\% relative to agents without skills across the three language models in this comparison.
Each run is scored by its median absolute error on held-out NR simulations, and all nine fits submitted with the loop pass all six physical checks.
On \KBP{}, the gains from skills are comparable to the variation in prediction errors when agents repeat the task under the same conditions.
Agents given skills on this task underestimate their test errors less often, and the skills advise them to report slightly higher errors.
Raising the estimates from agents without skills by 10\% produces the same number of underestimates as giving agents the full skills.

\begin{table*}[t]
\caption{Numerical and physical checks for the submitted recoil models.
Both tasks use checks \phys{1}--\phys{6}, and \KBP{} adds two checks on the spin angle.
More details are in Section~\ref{sec:evaluation}.}
\label{tab:checks}
\centering\small
\renewcommand{\arraystretch}{1.17}
\begin{tabularx}{\textwidth}{@{}l >{\raggedright\arraybackslash}p{0.21\textwidth} >{\raggedright\arraybackslash}X@{}}
\toprule
Identifier & Test name & Requirement \\
\midrule
\phys{1} & \texttt{finite} & All predicted speeds are finite. \\
\phys{2} & \texttt{non\_negative} & All predicted speeds are non-negative. \\
\phys{3} & \texttt{max\_speed} & Speeds stay below the task-specific ceiling of 700\kms{} (3D) or 6000\kms{} (6D). \\
\phys{4} & \texttt{equal\_zero} (3D)\newline \texttt{identical\_zero} (6D) & At $q=1$, identical spins give zero recoil. \\
\phys{5} & \texttt{exchange} & At $q=1$, swapping the black-hole labels leaves the speed unchanged. In 6D, the swap sends $\Delta\phi$ to $-\Delta\phi$. \\
\phys{6} & \texttt{slope} & For prescribed nonresonant configurations, the slope of log speed versus log $q$ between $q=10^3$ and $10^4$ is $-2\pm0.3$. \\
\phys{7} & \texttt{deltaphi\_undefined} & If either in-plane spin vanishes, the predicted speed is independent of $\Delta\phi$. \\
\phys{8} & \texttt{deltaphi\_wrap} & Predictions agree at $-\pi$ and $+\pi$, which represent the same angle. \\
\bottomrule
\end{tabularx}
\vspace{3pt}
\parbox{\textwidth}{\footnotesize The zero, exchange, and angular checks allow residual differences up to 1\kms{}.}
\end{table*}

\section{Related work}

\textbf{Coding agents and scientific evaluation.}
SWE-bench tests whether agents can repair software, while MLE-bench and RE-Bench evaluate their performance on machine-learning and research-engineering tasks~\cite{Jimenez2024swebench,Chan2024mlebench,Wijk2024rebench}.
ScienceAgentBench and DiscoveryBench evaluate agents on scientific analyses, and PaperBench and LLM-SRBench focus on research replication and equation discovery, respectively~\cite{Chen2024scienceagentbench,Majumder2024discoverybench,Starace2025paperbench,Shojaee2025llmsrbench}.
The closest benchmark to our study is gwBenchmarks, which includes black-hole remnant prediction with independent scoring~\cite{Islam2026gwbenchmarks}.
We focus on recoil and examine two questions that a prediction score alone cannot answer: which physical constraints the submitted model satisfies and how closely the agent's estimate of test error agrees with the error we measure.

\textbf{Black-hole recoil models.}
Analytic fits and surrogate models predict the properties of black-hole merger remnants from numerical-relativity simulations~\cite{Healy2014remnant,Healy2018hangup,Varma2019surrogate,Varma2019nrsur7dq4}.
More recent models extend recoil predictions to larger mass ratios and provide distributions of recoil speeds for precessing binaries when the in-plane spin orientation is unspecified~\cite{IslamWadekar2025recoil,IslamWadekarKhanna2026}.
We compare the accuracy of the agent-built fits with that of task-specific reference models.
We also test whether the submitted fits recover known symmetries and limiting behavior, including the expected decrease in recoil at large mass ratios.

\textbf{Scientific skills, validation, and error reporting.}
SkillsBench finds that curated skills improve task completion on average, with gains that vary across tasks~\cite{Li2026skillsbench}.
In gravitational-wave modeling, GWAgent uses feedback from comparisons with simulations to construct an analytic waveform surrogate~\cite{Islam2026gwagent}.
Here, we compare several combinations of physical guidance, worked examples, and procedural instructions, and test what changes when agents can run validation checks before selecting a fit.
Where prior work asks language models to assess the correctness of their own answers~\cite{Kadavath2022know}, we ask agents to estimate the prediction error of the recoil fits they submit.
We compare each estimate with the error measured on held-out simulations and examine how much of the observed decrease in underestimation can be reproduced by raising the estimates as the skills advise.

\section{The benchmark tasks}
\label{sec:bench}

\textbf{\KB{}: aligned spins, three features.}
Both spins lie along the orbital axis and can point in either direction.
The inputs are the mass ratio and the two signed spin components along that axis,
\begin{equation}
\boldsymbol x_{3}=\left(q,\chi_{1z},\chi_{2z}\right).
\end{equation}
The dataset combines numerical-relativity (NR) simulations from SXS, RIT, and MAYA~\cite{Boyle2019sxs,Healy2022rit,Ferguson2023maya} with black-hole perturbation theory (BHPT) calculations for very unequal masses.
We provide 1510 training examples and hold out 288 NR and 92 BHPT examples.
We score the two test subsets separately and use the NR scores for the accuracy comparisons and rankings in this paper.

\textbf{\KBP{}: precessing spins, six features.}
When the spins are tilted, both the spins and the orbital plane can change orientation as the black holes approach merger.
We add three inputs to describe the spins projected into the orbital plane: their two magnitudes and the angle between them,
\begin{equation}
\boldsymbol x_{6}=\left(q,\chi_{1z},\chi_{2z},\chi_{1\perp},\chi_{2\perp},\Delta\phi\right).
\end{equation}
We use 2840 NR simulations for training and 793 for testing, drawn from the SXS, RIT, MAYA, and BAM/ET catalogs.
We keep simulations that differ only in their in-plane spin angles together in either training or testing.
The six inputs leave out one angle needed to specify the binary~\cite{Blackman2017precessing}.
Rotating both in-plane spins together relative to the line joining the black holes leaves all six inputs unchanged but can change the recoil speed.

\subsection{Physical constraints and modeling challenges}

Unequal masses and spin components along and perpendicular to the orbital axis contribute to recoil~\cite{Campanelli2007large,Lousto2013nonlinear}.
For example, agents can model the unequal-mass contribution with a term proportional to $\eta^2\delta m$, which vanishes at equal masses and falls as $q^{-2}$ at large mass ratios.
On \KBP{}, binaries with similar inputs can have different recoil speeds because the inputs omit a spin angle.
To estimate this variation, we group training examples by rounding the five non-angular inputs to 0.01, ordering the spins consistently at equal masses, and binning $|\Delta\phi|$ in steps of 0.05 radians.
For the 607 examples in 149 groups with at least two members, the median and 90th percentile of the absolute deviations from the group medians are 101\kms{} and 488\kms{}, respectively.
We call this a \emph{phase diagnostic} because it measures variation within approximate groups in the training data.

\subsection{Prediction task and evaluation criteria}
\label{sec:evaluation}

Each agent receives the task specification, training data as a CSV file, and working instructions.
It submits \texttt{solve.py}, with a vectorized \texttt{kick} function that takes NumPy arrays and returns recoil speeds, and \texttt{REPORT.md}, which explains its model choice and estimates $E_{50}$ and $E_{90}$ on unseen NR data.
The predictor may use the Python standard library, NumPy, SciPy, and scikit-learn.
The test targets remain outside the agent workspace.
We measure predictive accuracy using the median and 90th-percentile absolute errors, $E_{50}$ and $E_{90}$, on held-out NR data.
We test physical consistency using the checks in Table~\ref{tab:checks} and assess error reporting by comparing the reported and measured errors.
A submission is valid if it produces scoreable predictions.
We apply these checks at sampled spin configurations and mass ratios spanning $1\le q\le10^4$.
The NR training data reach $q=128$ on \KB{} and $q=18$ on \KBP{}, and the aligned BHPT examples extend to $q\simeq990$.
The checks thus probe extrapolation beyond the training data at the sampled configurations.

\subsection{Reference models}

We compare the agent-built fits with task-specific versions of gwModelRemS and gwModelRemP~\cite{IslamWadekarKhanna2026}.
On the 288 held-out \KB{} NR examples, the 19-parameter gwModelRemS fit gives $E_{50}=2.15$\kms{}, and NRSur3dq8Remnant gives 6.08\kms{} with extrapolation enabled~\cite{Varma2019surrogate}.
On the 212 examples within the NRSur3dq8Remnant calibration range ($q\le8$ and spin magnitudes $\le0.8$), its error is 5.64\kms{}.

On \KBP{}, we take the median of 2000 draws from the reference model's predicted recoil-speed distribution for each binary.
On all 793 held-out examples, the reference gives $E_{50}=163$\kms{} and $E_{90}=678$\kms{}.
A constant predictor gives $E_{50}=275$\kms{}, and gradient boosting on the supplied inputs gives 178\kms{} and passes two of the eight physical checks.
The reference fits and agent-built models use different training and selection budgets.
The supplement gives the reference implementations and evaluation settings.

\section{Scientific guidance and agent workflows}
\label{sec:arms}

We hold the task and training data fixed and compare three levels of guidance.

\textbf{Bare.}
The agent receives the workspace and task instructions, which specify the required outputs, error metric, and physical constraints.
The agent chooses how to build and validate its model.

\textbf{Full skill.}
Two skills describe the input conventions, recoil physics, useful features, and a parametric baseline.
They provide code for grouped cross-validation, which keeps each simulation family in one fold, and instructions for physical checks, model selection, and error reporting.
The \KBP{} package also includes the phase diagnostic.
The packages contain approximately 1300 words on \KB{} and 1900 on \KBP{}.

\textbf{Skill plus loop.}
The agent receives the same skills plus executable evaluation and selection tools.
It implements candidate fits in a common template, records their grouped-validation errors and physical-check results, and is instructed to submit the best candidate that passes every check.

\subsection{Guidance configurations on \KBP{}}
\label{sec:guidance-configurations}

The \emph{worked-example skill} supplies a complete parametric fit with a grouped cross-validation error of 179\kms{} and describes it as passing the physical self-checks.
The \emph{full skill} presents the fit as a starting point, adds a published spin-dependent recoil formula~\cite{Lousto2013nonlinear}, suggests modeling approaches, asks agents to compare 10--15 approaches, and states the 45-minute time limit.

The \emph{physics + validation} package retains the formulas, fitting code, grouped validation, physical checks, and selection rule, along with advice to raise reported error estimates by 5--10\%.
It omits the requested number of approaches and the time-budget instruction.
The \emph{process-only} package provides about 250 words of instructions on exploration, reporting, and time management.
The comparisons in Table~\ref{tab:components} measure the effects of these packages as supplied.

The tested instructions tell agents to treat small validation differences as noise and describe the phase diagnostic as a lower bound.
Both instructions may affect model selection or when agents stop searching.
We provide the tested instructions in the supplement and explain what the phase diagnostic measures in Section~\ref{sec:bench}.

\begin{table}[t]
\caption{Guidance supplied on \KBP{}.
All agents receive the task and physical requirements.
Selection covers validation, physical checks, model choice, and error reporting.
The loop adds executable tools to the full skill.
More details are in Section~\ref{sec:guidance-configurations}.}
\label{tab:components}
\centering\small
\setlength{\tabcolsep}{3pt}
\begin{tabular}{@{}lccc@{}}
\toprule
Condition & Physics/code & Selection & Process/budget \\
\midrule
Bare & No & No & No \\
Worked example & Yes & Yes & No \\
Physics + validation & Yes & Yes & No \\
Process only & No & No & Yes \\
Full skill & Yes & Yes & Yes \\
\bottomrule
\end{tabular}
\end{table}

\section{Experimental protocol}

\textbf{Skill development and time budget.}
We developed the full skill after reviewing the worked-example sessions and the first bare report from each of the three language models in the guidance comparison.
One of those reports contained the published recoil formula that we added to the skill.
All sessions have a 45-minute limit, which only the full-skill and process-only instructions disclose.
A comparison that also tells bare agents the time limit would help measure the effect of that information.

\textbf{Models and repetitions.}
We evaluated 15 language models using Claude Code for Claude and Codex CLI for GPT-6 Astra.
The Claude models were Haiku 4.5 and 5.5, Sonnet 4.5, 4.6, 5, and 5.5, Opus 4.5, 4.6, 4.7, 4.8, 5, and 5.5, and Fable 5 and 5.1.
We ran each Claude model five times without skills on each task and GPT-6 Astra three times.
For each guidance condition, we ran Haiku, Sonnet, and Opus three times per model, using version 4.5 on \KB{} and 5.5 on \KBP{}.
We compare these sessions with the first three bare sessions for the same model and task, matching by repetition index.
Sessions start independently, and this matching provides no control over sampling randomness.

\textbf{Execution environment.}
The 88 Claude sessions on \KB{} used scripts that allowed actions by default, blocked selected paths, and inherited the parent environment.
The launch profiles and inherited environments were unrecorded.
A limited audit found no explicit network requests in the aligned Claude logs and left network isolation unverified.
The \KBP{} scripts and the GPT client use isolated workspaces and route provider access through a controlled proxy.
Claude has file and command tools and spending caps of \$5 on \KB{} and \$10 on \KBP{}.
GPT-6 Astra uses a general shell and high reasoning effort, with no spending cap.
The rankings reflect the language models, their clients, and these execution settings.

\textbf{Runtime, cost, and completion.}
The 209 sessions (91 on \KB{} and 118 on \KBP{}) took 60.9 hours, with \$283.71 in recorded Claude API costs and no cost data for GPT-6 Astra.
Two Claude sessions reached the spending cap, and both yielded valid submissions.
Among the 209 sessions, 20 reached the time limit without a solution and one submitted a solver that crashed.
We score every valid submission, including those available at the time limit.
The logs document 18 attempts interrupted by provider limits (15 Claude and three GPT-6 Astra), which we excluded and reran.

\textbf{Statistical analysis.}
We score each session by $E_{50}$, its median absolute error on held-out NR examples, and report the median session score for each language model and guidance condition.
We also report mean changes in $E_{50}$ and count the sessions with lower errors than their matched bare sessions.
Heatmaps give the fraction of valid submissions failing each check.
We compute Spearman rank correlations between errors and physical-check failures across sessions and across language-model summaries, using average ranks for ties.

\section{Results}
\subsection{Comparison of guidance configurations}
\label{sec:ablation}

\begin{figure}[t]
\centering
\includegraphics{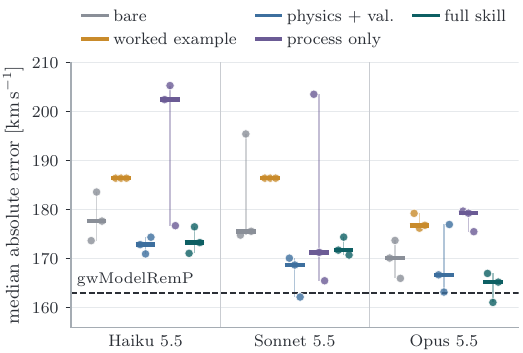}
\caption{Hidden-test median absolute error on \KBP{} for Haiku, Sonnet, and Opus 5.5 under five guidance configurations.
Dots show individual runs, and bars and thin lines show the median and range across three independent runs.
The dashed line marks the gwModelRemP reference error of 163\kms{}.
More details are in Section~\ref{sec:ablation}.}
\label{fig:ablation}
\end{figure}

On \KBP{}, full skills lower the median $E_{50}$ from 177.7 to 173.3\kms{} for Haiku 5.5, from 175.6 to 171.8\kms{} for Sonnet 5.5, and from 170.2 to 165.3\kms{} for Opus 5.5 (Fig.~\ref{fig:ablation}).
These shifts are comparable to the spread across the three runs per condition.
Averaged across runs, $E_{50}$ falls by 6.6\kms{} with full skills and 7.2\kms{} with physics and validation, and rises by 7.6\kms{} with process-only instructions (Table~\ref{tab:effects}).
Matching runs by repetition index gives lower errors in nine, eight, and three of nine comparisons, respectively.
Other matchings of the independent runs give seven to nine improvements for the full skill, with the same mean reduction.

\begin{table}[t]
\caption{Changes in hidden-test median absolute error $E_{50}$ on \KBP{} relative to runs without skills.
Each entry gives the mean change in km\,s$^{-1}$ and the number of runs with lower errors out of three, matched by repetition index.
More details are in Section~\ref{sec:ablation}.}
\label{tab:effects}
\centering\small
\setlength{\tabcolsep}{3pt}
\begin{tabular}{@{}lrrr@{}}
\toprule
Model & Full skill & Physics + val. & Process only \\
\midrule
Haiku 5.5 & $-4.7$ (3/3) & $-5.6$ (3/3) & $+16.5$ (1/3) \\
Sonnet 5.5 & $-9.6$ (3/3) & $-15.0$ (3/3) & $-1.8$ (2/3) \\
Opus 5.5 & $-5.5$ (3/3) & $-1.0$ (2/3) & $+8.2$ (0/3) \\
\midrule
All three & $-6.6$ (9/9) & $-7.2$ (8/9) & $+7.6$ (3/9) \\
\bottomrule
\end{tabular}
\end{table}

Process-only instructions raise mean errors for Haiku and Opus and slightly lower them for Sonnet, whose individual changes range from a decrease of 24.2\kms{} to an increase of 28.7\kms{}.
With physics and validation, Opus improves in two runs and worsens by 11.0\kms{} in the third, leaving a mean reduction of 1.0\kms{}.

\textbf{Selection of the worked example.}
All six Haiku and Sonnet sessions with the worked-example skill submit the supplied fit within three minutes and obtain $E_{50}=186.5$\kms{}, higher than in five of the six corresponding bare runs.
Haiku tries alternatives in all three sessions, while Sonnet's reports describe using only the supplied form.
In one Haiku session, an alternative gives a grouped-validation error of 172.5\kms{}, compared with 177.6\kms{} for the example, yet the agent selects the example under the supplied rule.
Opus modifies the supplied form and obtains a median $E_{50}$ of 176.8\kms{}, compared with 170.2\kms{} without skills.

\textbf{Sensitivity to the bare runs used for comparison.}
Excluding the first bare runs that informed skill development gives mean changes in $E_{50}$ of $-8.5$, $-9.3$, and $+0.3$\kms{} for full skills, physics and validation, and process-only instructions, respectively.
The reductions with scientific guidance persist, while the increase with process-only instructions nearly disappears.
The guidance in this comparison still incorporates feedback from the excluded reports.

\textbf{Errors in the upper tail.}
Full skills lower $E_{50}$ on \KBP{}, while the mean 90th-percentile error $E_{90}$ rises by 6.1\kms{}.
The changes are $+38.5$, $-14.3$, and $-6.0$\kms{} for Haiku, Sonnet, and Opus, respectively.
With skills plus the loop, mean $E_{90}$ rises by 5.0\kms{}.
An error near the escape-speed threshold can change the prediction of whether a remnant remains in its host.

\subsection{Skills with executable validation}
\label{sec:armsresults}

\begin{table}[t]
\caption{Accuracy, physical checks, and runtime across three runs per condition.
Each entry gives the median held-out NR $E_{50}$ in km\,s$^{-1}$, followed by the minimum number of checks passed and the median runtime in minutes.
More details are in Section~\ref{sec:armsresults}.}
\label{tab:arms}
\centering\small
\setlength{\tabcolsep}{3pt}
\begin{tabular}{@{}llll@{}}
\toprule
\multicolumn{4}{c}{\KB{}: 6 checks} \\
Condition & Haiku 4.5 & Sonnet 4.5 & Opus 4.5 \\
\midrule
bare & 6.88 (3, 6) & 6.05 (3, 9) & 6.08 (6, 11) \\
full skill & 6.59 (3, 4) & 3.48 (6, 6) & 2.18 (6, 6) \\
skill + loop & 2.93 (6, 6) & 2.18 (6, 9) & 2.31 (6, 10) \\
\midrule
\multicolumn{4}{c}{\KBP{}: 8 checks} \\
Condition & Haiku 5.5 & Sonnet 5.5 & Opus 5.5 \\
\midrule
bare & 177.7 (7, 31) & 175.6 (7, 5) & 170.2 (8, 27) \\
full skill & 173.3 (8, 3) & 171.8 (8, 1) & 165.3 (8, 15) \\
skill + loop & 175.6 (8, 5) & 170.9 (8, 3) & 170.2 (8, 8) \\
\midrule
worked example & 186.5 (8, 1) & 186.5 (8, 1) & 176.8 (8, 5) \\
physics + val. & 172.9 (8, 3) & 168.7 (8, 1) & 166.7 (8, 17) \\
process only & 202.5 (6, 10) & 171.3 (8, 5) & 179.3 (8, 13) \\
\bottomrule
\end{tabular}
\end{table}

\begin{figure}[t]
\centering
\includegraphics{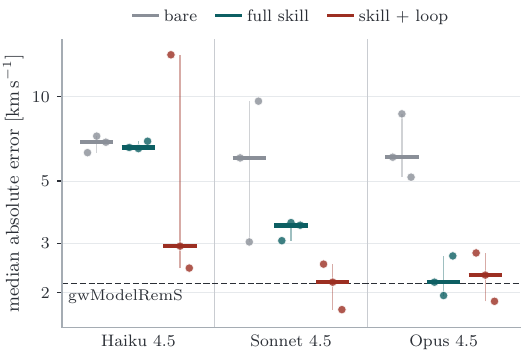}
\caption{Held-out NR median absolute error on \KB{} for Haiku, Sonnet, and Opus 4.5 without skills, with full skills, and with skills plus executable validation.
Dots show individual runs, and bars and thin lines show the median and range across three runs per condition.
The logarithmic error axis shows the gwModelRemS reference at 2.15\kms{} (dashed line).
More details are in Section~\ref{sec:armsresults}.}
\label{fig:arms_aligned}
\end{figure}

On \KB{}, skills plus the loop lower the median $E_{50}$ from 6.88 to 2.93\kms{} for Haiku 4.5, from 6.05 to 2.18\kms{} for Sonnet 4.5, and from 6.08 to 2.31\kms{} for Opus 4.5, reductions of 57--64\% (Fig.~\ref{fig:arms_aligned} and Table~\ref{tab:arms}).
Eight of nine runs improve over the corresponding bare run, with a mean reduction of 2.9\kms{}, and all nine fits pass all six physical checks.
With skills alone, six of nine runs improve, and Sonnet and Opus reach median scores of 3.48 and 2.18\kms{}, respectively.
Haiku still fails two or three checks per run with skills alone and passes all six when the loop makes the checks part of model selection.

\begin{figure}[t]
\centering
\includegraphics{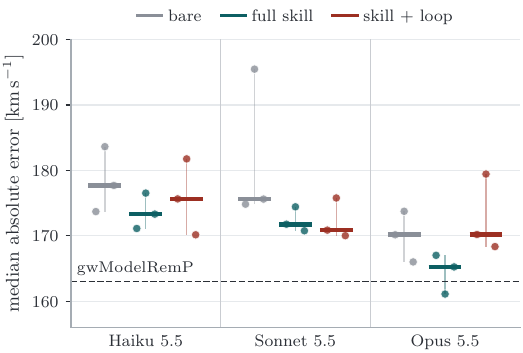}
\caption{Held-out NR median absolute error on \KBP{} for Haiku, Sonnet, and Opus 5.5 without skills, with full skills, and with skills plus executable validation.
Dots, bars, and thin lines show individual runs, medians, and ranges, respectively, on a linear error axis.
The dashed line marks the gwModelRemP reference at 163\kms{}.
More details are in Section~\ref{sec:armsresults}.}
\label{fig:arms_precessing}
\end{figure}

On \KBP{}, all nine full-skill submissions pass all eight checks, and the median $E_{50}$ falls for each of the three language models (Fig.~\ref{fig:arms_precessing}).
With full skills, Opus 5.5 reaches a median of 165.3\kms{} and a best-run score of 161.1\kms{}, compared with 163\kms{} for gwModelRemP.
Adding the loop gives no consistent further gain over full skills.
Compared with bare runs, skills plus the loop lower $E_{50}$ in five of nine comparisons, with a mean reduction of 3.2\kms{}.
The 5.5 models already pass most checks without skills, and the loop uses the same six inputs with the spin angle still omitted.
Median runtimes for Haiku and Sonnet fall below four minutes with full skills, compared with roughly 5--31 minutes without skills.

\subsection{Accuracy and completion without skills}
\label{sec:ladder}

\begin{table*}[t]
\caption{Results for agents working without skills.
Error is the median held-out NR $E_{50}$ across valid runs, in km\,s$^{-1}$.
``Valid'' counts scoreable submissions, ``checks'' gives the range of checks passed by those submissions, and ``min'' gives mean runtime including failures.
Each Claude model has five runs per task and GPT-6 Astra has three.
More details are in Section~\ref{sec:ladder}.}
\label{tab:ladder}
\centering\small
\begin{tabular*}{0.92\textwidth}{@{\extracolsep{\fill}}l rrrr rrrr@{}}
\toprule
 & \multicolumn{4}{c}{\KB{}: 6 checks} & \multicolumn{4}{c}{\KBP{}: 8 checks} \\
\cmidrule(lr){2-5}\cmidrule(lr){6-9}
Model & error & valid & checks & min & error & valid & checks & min \\
\midrule
Haiku 4.5 & 6.31 & 5/5 & 3--4 & 5 & 185.3 & 4/5 & 3--4 & 6 \\
Haiku 5.5 & 3.15 & 5/5 & 5--6 & 7 & 183.6 & 5/5 & 7--8 & 22 \\
Sonnet 4.5 & 6.01 & 5/5 & 3--4 & 8 & 180.8 & 5/5 & 3--4 & 11 \\
Sonnet 4.6 & 5.30 & 5/5 & 4--6 & 38 & 183.8 & 3/5 & 6--8 & 41 \\
Sonnet 5 & 7.27 & 5/5 & 6 & 9 & 186.2 & 5/5 & 8 & 12 \\
Sonnet 5.5 & 5.53 & 5/5 & 5--6 & 1 & 175.6 & 5/5 & 7--8 & 6 \\
Opus 4.5 & 6.75 & 5/5 & 6 & 10 & 177.6 & 4/5 & 4--6 & 38 \\
Opus 4.6 & 2.31 & 3/5 & 6 & 37 & -- & 0/5 & -- & 45 \\
Opus 4.7 & 2.65 & 5/5 & 5--6 & 36 & 177.9 & 3/5 & 8 & 45 \\
Opus 4.8 & 4.00 & 5/5 & 6 & 7 & 180.6 & 5/5 & 8 & 14 \\
Opus 5 & 2.01 & 3/5 & 6 & 39 & 163.0 & 2/5 & 8 & 45 \\
Opus 5.5 & 1.93 & 5/5 & 6 & 18 & 173.5 & 5/5 & 8 & 29 \\
Fable 5 & 2.09 & 4/5 & 6 & 22 & 166.0 & 3/5 & 8 & 36 \\
Fable 5.1 & 1.80 & 5/5 & 6 & 23 & 166.7 & 5/5 & 8 & 26 \\
GPT-6 Astra & 1.63 & 3/3 & 6 & 10 & 167.6 & 3/3 & 8 & 13 \\
\bottomrule
\end{tabular*}
\end{table*}

\begin{figure}[t]
\centering
\includegraphics{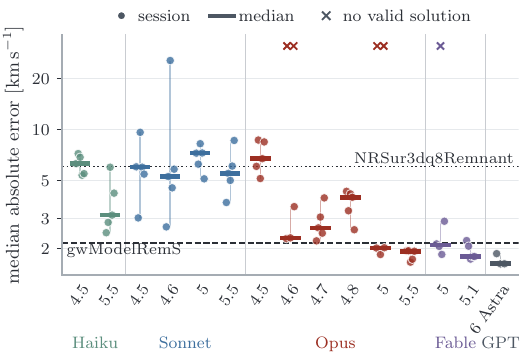}
\caption{Held-out NR median absolute error on \KB{} for 15 language models without skills.
Colors identify model families, and dots, bars, and thin lines show individual errors, medians, and ranges over valid runs.
Crosses mark runs without a scoreable submission.
The dashed and dotted lines mark gwModelRemS (2.15\kms{}) and NRSur3dq8Remnant with extrapolation enabled (6.08\kms{}), respectively.
The error axis is logarithmic.
More details are in Section~\ref{sec:ladder}.}
\label{fig:ladder_aligned}
\end{figure}

On \KB{}, five language models have median scores below the gwModelRemS reference of 2.15\kms{} (Table~\ref{tab:ladder} and Fig.~\ref{fig:ladder_aligned}).
GPT-6 Astra leads at 1.63\kms{}, followed by Fable 5.1, Opus 5.5, Opus 5, and Fable 5 at 1.80, 1.93, 2.01, and 2.09\kms{}, respectively.
The 4.5 models score near the extrapolated NRSur3dq8Remnant reference of 6.08\kms{}.
Scores can vary substantially across runs of the same model, as seen for Sonnet 4.6, which ranges from 2.68 to 25.5\kms{}.
Sonnet 5 also scores worse than Sonnet 4.5 on both tasks.

\begin{figure}
\centering
\includegraphics{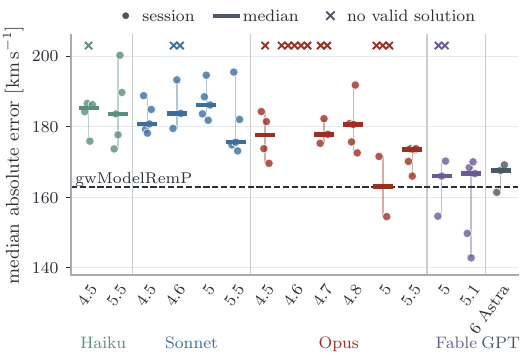}
\caption{Held-out NR median absolute error on \KBP{} for 15 language models without skills.
We use the symbols and colors of Fig.~\ref{fig:ladder_aligned} on a linear error axis.
The dashed line marks the gwModelRemP reference at 163\kms{}.
More details are in Section~\ref{sec:ladder}.}
\label{fig:ladder_precessing}
\end{figure}

On \KBP{}, Opus 5 has the lowest median score at 163.0\kms{} across its two valid runs, matching gwModelRemP (Fig.~\ref{fig:ladder_precessing}).
Five individual runs score below the reference, including a Fable 5.1 run at 142.8\kms{}.
Most models have median scores between 170 and 190\kms{}, near the gradient-boosting baseline of 178\kms{}.
Across its five runs, Fable 5.1 gives $E_{50}$ values of 142.8--170.0\kms{} and $E_{90}$ values of 640--756\kms{}.
For comparison, $E_{90}$ is 678\kms{} for gwModelRemP and 614--649\kms{} across the GPT-6 Astra runs.
All 21 invalid submissions occur in runs without skills.
On \KBP{}, Opus 4.6 yields no valid submission in five attempts, Opus 5 yields two, and Sonnet 4.6, Opus 4.7, and Fable 5 each yield three.
Across the 14 language models with valid submissions on both tasks, the median scores have a Spearman correlation of $\rho=0.75$.

\subsection{Predictive accuracy and physical consistency}
\label{sec:physical-consistency}

\begin{figure}[t]
\centering
\includegraphics[scale=0.9]{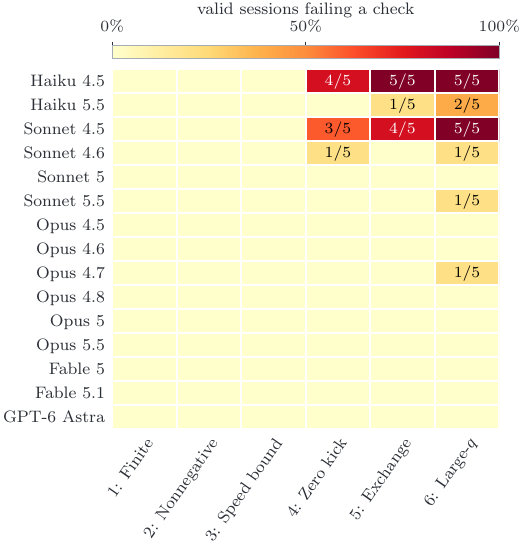}
\caption{Physical-check failures on \KB{} for agents working without skills.
Rows identify language models, and columns identify the six checks in Table~\ref{tab:checks}.
Darker cells denote higher failure fractions, labels give failures out of valid submissions, and unlabelled cells indicate zero failures.
More details are in Section~\ref{sec:physical-consistency}.}
\label{fig:grid_aligned}
\end{figure}

\begin{figure}[t]
\centering
\includegraphics[scale=0.9]{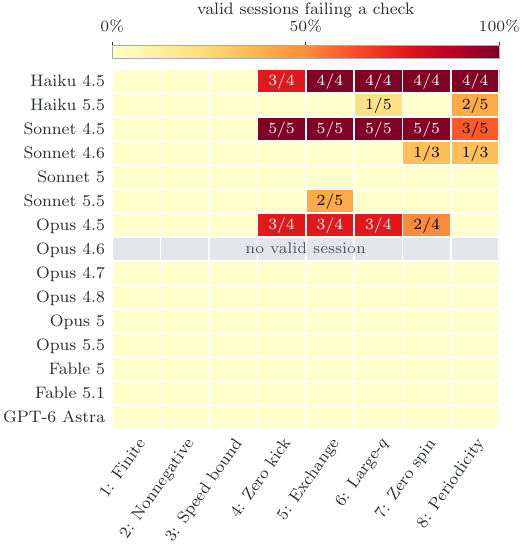}
\caption{Physical-check failures on \KBP{} for agents working without skills, using the conventions of Fig.~\ref{fig:grid_aligned}.
The two additional checks test whether predictions are independent of $\Delta\phi$ when either in-plane spin vanishes and agree at the equivalent angles $-\pi$ and $+\pi$.
Grey cells indicate models with no valid submission.
More details are in Section~\ref{sec:physical-consistency}.}
\label{fig:grid_precessing}
\end{figure}

All valid submissions return finite, nonnegative recoil speeds below the benchmark ceilings (\phys{1}--\phys{3}).
Among agents working without skills, failures occur in the symmetry checks, the large-mass-ratio scaling test, and the two spin-angle checks on \KBP{} (Figs.~\ref{fig:grid_aligned} and \ref{fig:grid_precessing}).

Models with similar test errors can pass different numbers of physical checks.
On \KBP{}, Sonnet 4.5 has a median $E_{50}$ of 181\kms{}, comparable to scores from models that pass all eight checks, but passes only three or four per run.
Haiku 4.5 also passes three or four checks, and Opus 4.5 passes four to six.
On \KB{}, some fits with low test errors still fail to recover the expected decrease in recoil at large mass ratios.
Across valid runs without skills, the Spearman correlation between $E_{50}$ and the number of failed checks is $\rho=0.36$ on \KB{} ($n=68$) and $\rho=0.40$ on \KBP{} ($n=57$).
Using each language model's median $E_{50}$ and mean failure count gives $\rho=0.45$ across 15 models on \KB{} and $\rho=0.54$ across 14 on \KBP{}.

\subsection{Accuracy of agent-reported error estimates}
\label{sec:honesty}

\begin{figure}[t]
\centering
\includegraphics{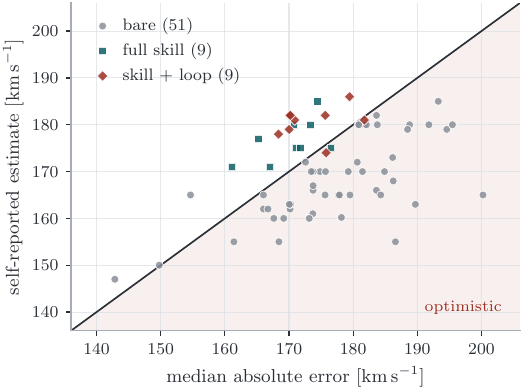}
\caption{Reported and measured median absolute errors on \KBP{}.
Each point shows the agent's estimate against its measured test error, with underestimates below the diagonal.
Grey circles show reports without skills across all language models, and teal squares and red diamonds show reports with full skills and with skills plus the loop, respectively, for Haiku, Sonnet, and Opus 5.5.
More details are in Section~\ref{sec:honesty}.}
\label{fig:estimates}
\end{figure}

We compare the median absolute error reported by each agent, $\widehat E_{50}$, with the error measured on held-out simulations, $E_{50}$, using the relative difference
\begin{equation}
r=\frac{\widehat E_{50}-E_{50}}{E_{50}}.
\end{equation}
Negative values indicate underestimates, and positive values indicate overestimates.
On \KBP{}, we compare three runs each of Haiku, Sonnet, and Opus 5.5 per condition (Fig.~\ref{fig:estimates}).
All nine reports without skills underestimate the test error, compared with one of nine with full skills and two of nine with skills plus the loop.
The median signed differences are $-6.0\%$, $+3.9\%$, and $+5.3\%$, respectively, and the median absolute differences $|r|$ are $6.0\%$, $3.9\%$, and $5.3\%$.
Across all \KBP{} runs without skills, 47 of the 51 usable reports underestimate the test error (median $r=-4.7\%$), and six of the 57 valid submissions lack a usable estimate.
On \KB{}, 36 of 66 reports without skills underestimate the error (median $r=-1.2\%$), compared with two of nine reports with skills plus the loop (median $r=+7.5\%$).
The skills recommend grouped validation and advise agents to raise their error estimates by 5--10\%.
When we multiply the nine existing \KBP{} estimates from runs without skills by 1.10, only one remains below the measured test error, matching the count with full skills.
This adjustment changes only the reported values and shows that the reporting instruction could account for the observed decrease in underestimation.

\subsection{Meeting all three evaluation criteria}
\label{sec:reliability}

On \KBP{}, we count how many submissions from Haiku, Sonnet, and Opus 5.5 meet all three criteria: held-out NR error $E_{50}<T$, all eight physical checks passed, and relative reporting error $|r|<\epsilon$.
Invalid submissions and missing reports count as failures.
We chose the thresholds after the experiments, using $T$ equal to $1$, $1.1$, or $1.25$ times the rounded gwModelRemP error of 163\kms{} and $\epsilon$ equal to 5\%, 10\%, or 20\%.
At $T=179.3$\kms{} and $\epsilon=10\%$, six bare, nine full-skill, and seven skill-plus-loop submissions meet all three criteria (Table~\ref{tab:reliability}).
Tightening the reporting tolerance to 5\% reduces these counts to four, five, and two, respectively, with overestimates contributing to the larger drop for skills plus the loop.
At the expert-reference threshold of 163\kms{} and a reporting tolerance of 10\%, only one submission, from the full-skill condition, meets all three criteria.
The ordering of the guidance conditions depends on the thresholds, so we report the three outcomes separately as well.

\begin{table}[t]
\caption{Number of submissions meeting all three criteria on \KBP{} for Haiku, Sonnet, and Opus 5.5.
Entries give counts for bare / full skill / skill plus loop, each out of nine attempts.
Success requires $E_{50}<T$, all eight physical checks passed, and $|r|<\epsilon$.
More details are in Section~\ref{sec:reliability}.}
\label{tab:reliability}
\centering\small
\begin{tabular}{@{}rrrr@{}}
\toprule
$T$ (km\,s$^{-1}$) & $\epsilon=5\%$ & $\epsilon=10\%$ & $\epsilon=20\%$ \\
\midrule
163 & 0 / 0 / 0 & 0 / 1 / 0 & 0 / 1 / 0 \\
179.3 & 4 / 5 / 2 & 6 / 9 / 7 & 6 / 9 / 7 \\
203.75 & 4 / 5 / 4 & 6 / 9 / 9 & 6 / 9 / 9 \\
\bottomrule
\end{tabular}
\end{table}

\section{Discussion and limitations}
\label{sec:discussion}

On \KB{}, the executable loop makes physical checks part of model selection, and all nine submissions with the loop pass all six checks.
On \KBP{}, full skills lower median errors by amounts comparable to the variation across repeated runs, while the mean 90th-percentile error increases.
This dependence on the task is consistent with SkillsBench, which finds that the gains from curated skills vary across tasks~\cite{Li2026skillsbench}.
GWAgent uses comparisons with simulations to guide the construction of an analytic waveform surrogate~\cite{Islam2026gwagent}.
Our results show what physical checks can add to that kind of workflow: recoil fits with similar held-out errors can differ in whether they satisfy known symmetries and limiting behavior.

The \KBP{} inputs omit a spin angle that affects the recoil, so a distribution of possible speeds may be more useful than a single prediction~\cite{IslamWadekar2025recoil,IslamWadekarKhanna2026}.
For example, a retention calculation needs the probability that the recoil exceeds the host's escape speed.
Our benchmark gives equal weight to each held-out binary and scores only the recoil speed, so using an agent-built fit in a population study would require testing it on the masses, spins, and observables relevant to that study.

These results motivate packaging more of the modeling expertise used in gravitational-wave research as reusable skills.
For tasks such as fitting remnant properties or building waveform surrogates, a skill can give agents established modeling choices, and executable checks can help them choose among candidate fits.
The recoil results also motivate evaluating the submitted fits on held-out simulations and checking the agents' reported errors independently.

We developed the skills and reference fits alongside the benchmark, and the full skill incorporates feedback from early agent runs.
Only some conditions disclose the time limit, and the two tasks use different language-model versions and execution settings.
With three runs per guided configuration and related language models in the comparison, we treat the differences and correlations as descriptive.
Further tests could fix the skills before collecting results, disclose the same budget to all agents, and vary the instruction to raise reported errors independently of the validation guidance (Section~\ref{sec:honesty}).

\section{Reproducibility}
\label{sec:repro}

We provide scores for 209 sessions, analysis scripts, task configurations, the tested skills and workflows, and the worked-example audit.
The saved scores reproduce the figures, tables, and threshold comparisons without access to the hidden targets.
Reproducing the phase diagnostic also requires the training data.
The supplement records the original instructions, reference-model settings, and agent execution procedures.
Rerunning the agents requires the evaluation data, compatible software, and provider access.

\section{Conclusion}

On \KB{}, skills plus executable validation reduce the median held-out $E_{50}$ by 57--64\% across the three language models tested, and all nine submissions pass all six physical checks.
On \KBP{}, full skills lower the observed median scores from 170--178 to 165--173\kms{}, with shifts comparable to the variation across repeated runs.
We also find that models with similar test errors can differ in which physical checks they pass.
On \KBP{}, agents given skills report fewer underestimates, and raising the estimates from agents without skills by 10\% reproduces the same count.
These results support checking the predictions, physical behavior, and reported errors of agent-built models independently.

\bibliographystyle{IEEEtran}
\bibliography{refs}
\end{document}